# Goodbye Lenin: Why the “post-Soviet” category no longer works in scientometrics

**Serhii Nazarovets**[1, 2]

[1] Borys Grinchenko Kyiv Metropolitan University, 18/2 Bulvarno-Kudriavska Str., 04053 Kyiv, Ukraine;
[2] French Research Center in Humanities and Social Sciences (CEFRES, UAR 3138 CNRS–MEAE), Prague, Czech Republic;
https://orcid.org/0000-0002-5067-4498

**Abstract**

More than three decades after the collapse of the Soviet Union, its geopolitical shadow remains surprisingly persistent in scientometric research. This study examines the continued use of the “post-Soviet” category to group research systems that have followed increasingly divergent trajectories. A qualitative analysis of recent studies in leading scientometric and information science journals shows that the category is predominantly used analytically, rarely justified, and overwhelmingly associated with homogenizing interpretations. Russian institutional involvement is common among the analysed publications, although the practice extends beyond Russian-affiliated authors. Meanwhile, contemporary developments, from European integration in the Baltic States to the wartime transformation and reorientation of Ukrainian science, make the assumption of a coherent “post-Soviet” research space increasingly difficult to sustain. The persistence of the category therefore appears to reveal more about the durability of analytical habits than about the research systems it claims to describe. Scientometric comparisons should follow contemporary empirical realities, not the political geography of a state that disappeared in 1991.

## 1. Introduction

Comparative analyses of national research systems are a core methodological approach in scientometric research, enabling the identification of global and regional patterns in the organisation and performance of science. Such comparisons typically rely on analytically meaningful groupings of countries, either based on structural similarity [1–3] or on established political and economic blocs, such as the European Union [4], the Organisation for Economic Co-operation and Development [5], or BRICS [6]. In this context, grouping is not merely descriptive but serves as an analytical device that allows researchers to account for shared institutional legacies, policy frameworks, and structural conditions shaping national research systems.

At the same time, the validity of comparative conclusions depends critically on the appropriateness of the selected grouping. Scientometric studies have long demonstrated that analytical results are sensitive to classification choices, and that inappropriate aggregation can lead to misleading interpretations [7–9]. While this insight has been primarily developed in relation to disciplinary classification, the same logic applies to the grouping of countries: comparisons are only meaningful when the units under analysis share relevant structural characteristics.

Despite this, scientometric literature continues to employ the category “post-Soviet countries”, referring to the 15 states that gained or restored independence after the dissolution of the USSR. The term originated in the early 1990s as a pragmatic descriptor for a newly formed geopolitical space and was quickly institutionalised in area studies and political science, as well as in empirical comparative research. Early scholarship treated these countries as a relatively coherent analytical domain shaped by shared institutional legacies and common processes of transformation following the collapse of the Soviet system [10–11].

However, the assumption of coherence underlying the “post-Soviet” category has been increasingly challenged. Comparative research has demonstrated substantial divergence in political, economic, and institutional development across these countries already since the late 1990s [12]. In parallel, conceptual critiques have pointed out that the term is temporally overstretched and continues to define societies primarily through their past rather than present conditions [13]. More recent scholarship has gone further by highlighting the epistemic limitations of such labels, arguing that they reproduce hierarchical structures of knowledge and position the region as derivative in relation to dominant analytical frameworks [14].

These concerns are particularly relevant for scientometric analysis. Over the past three decades, the former Soviet republics have developed fundamentally different research systems, characterised by divergent funding models, governance structures, levels of internationalisation, and patterns of scientific collaboration. Some countries have integrated into European and global research infrastructures, while others have followed distinct institutional trajectories. As a result, treating them as a single analytical unit risks conflating structurally dissimilar systems and obscuring meaningful variation.

Finally, major geopolitical transformations have introduced additional structural breaks that further differentiate these countries. The enlargement of the European Union, shifts in international collaboration patterns, and, most critically, the full-scale Russian invasion of Ukraine have significantly reshaped scientific cooperation, mobility, and funding flows in the region. These processes have intensified divergence rather than reinforced commonality.

This study addresses a simple but important question: how and why is the “post-Soviet” category still used in contemporary scientometric research? While the term is often taken for granted, its analytical role and justification are rarely made explicit. The aim of this paper is to examine how this category is applied in recent literature and whether it reflects meaningful similarities between the countries it groups together. By doing so, the study seeks to clarify whether the continued use of the “post-Soviet” label remains analytically useful in current scientometric practice. The study is exploratory and focuses specifically on the use of this category within a deliberately selected corpus of contemporary scientometric literature, rather than its use across academic research more broadly.

## 2. Methodology

This study examines how the category “post-Soviet” is used in contemporary scientometric and research evaluation literature. The analysis focuses on leading journals in the field, including *Scientometrics, Journal of Informetrics, Quantitative Science Studies, Research Evaluation, Journal of the Association for Information Science and Technology, Journal of Data and Information Science, Journal of Documentation, and Information Processing & Management*. These journals were selected to capture the core publication venues where bibliometric and information science research is most actively developed. The corpus was therefore deliberately field-specific: the purpose was to examine the use of the category within scientometric research, not to map its use across disciplines.

The data collection was conducted in the Web of Science Core Collection on March 24, 2026. The search was limited to selected journals using the source title field. The query included the following terms: “post-Soviet”, “former Soviet”, “ex-USSR”, and “FSU”. The search was restricted to the title, abstract, and keyword fields, and to publications published from 2015 onwards. This approach assumes that when a regional label such as “post-Soviet” serves as a primary analytical lens, it is likely to be explicitly reflected in the visible metadata of a publication. While some studies might refer to the term only within the full text, such uses are unlikely to represent a central analytical framing.

The initial set of records was screened manually. Only those studies were included in the final dataset in which the category “post-Soviet” (or its variants) was used as part of a comparative, regional, or analytical framework. Studies where the term appeared only incidentally or without analytical relevance were excluded. The final dataset consisted of 14 articles. While the dataset is relatively small, it captures core publication venues where such categorizations are most visible and analytically explicit. The resulting dataset is small by design and is used for exploratory qualitative analysis rather than for estimating the prevalence of the category across the wider scholarly literature.

Each article was coded according to a set of predefined variables. These included basic bibliographic information (title, year, journal, and author affiliations), the presence of at least one author affiliated with a Russian institution, the type of use of the “post-Soviet” category, and the interpretation of this category. Russian affiliation was coded as present if at least one co-author was affiliated with a Russian institution.

The type of use was classified as contextual or analytical, depending on the role the category played in the study. Contextual use refers to cases where the term appears as a background or geographic reference without shaping the analytical design. Analytical use refers to cases where the category is used as part of the comparative framework or as a variable structuring the analysis.

Interpretation was coded as either homogenizing or heterogeneous. A study was classified as homogenizing when the “post-Soviet” category was used as a shared explanatory or grouping framework, even if internal differences between countries were acknowledged. A study was classified as heterogeneous only when internal diversity was explicitly emphasized and treated as analytically central, rather than as variation within a common historical or institutional trajectory. In addition, each study was coded for its primary thematic context (e.g., collaboration, research evaluation, publication practices, or research systems).

Overall, the analysis combines qualitative coding with a descriptive comparison of patterns across studies. It does not assess the empirical findings of the reviewed articles, but examines how the “post-Soviet” category is constructed and used as an analytical device in contemporary scientometric research.

## 3. Results

### *3.1. Overview of the dataset*

The final dataset consists of 14 articles published between 2018 and 2026 that use the category “post-Soviet” (or its variants) in the context of scientometric or research evaluation studies. The majority of these papers were published in *Scientometrics*, while only one article each appeared in other journals, including *Journal of the Association for Information Science and Technology* and *Research Evaluation*.

The analysed studies cover a range of topics, including international scientific collaboration, research evaluation and metrics, publication practices, and the organisation of research systems. In most cases, the category “post-Soviet” is used to define a group of countries as a unit of analysis, either explicitly as part of the study design or as a framing device for defining the scope of analysis. Table 1 provides an overview of the selected studies and their coding.

**Table 1. Overview of studies using the “post-Soviet” category in scientometric research**

| Authors | Years | Source title | Russian affiliation | Type of use | Interpretation |
| --- | --- | --- | --- | --- | --- |
| Gzoyan, Sivertsen and Sargsyan [15] | 2026 | Scientometrics | No | Analytical | Heterogeneous |
| Abramo et al. [16] | 2025 | Scientometrics | No | Contextual | Homogenizing |
| Panova, Matveeva and Sterligov [17] | 2025 | JASIST | Yes | Analytical | Homogenizing |
| Kosyakov and Guskov [18] | 2024 | Scientometrics | Yes | Contextual | Homogenizing |
| Macháček [19] | 2023 | Research Evaluation | No | Analytical | Homogenizing |
| Matveeva, Batagelj and Ferligoj [20] | 2023 | Scientometrics | Yes | Analytical | Homogenizing |
| Kataeva et al. [21] | 2023 | Scientometrics | No | Analytical | Homogenizing |
| Ovezmyradov [22] | 2023 | Scientometrics | No | Analytical | Homogenizing |
| Lovakov, Chankseliani and Panova [23] | 2022 | Scientometrics | Yes | Analytical | Homogenizing |
| Lovakov, Panova and Yudkevich [24] | 2022 | Scientometrics | Yes | Analytical | Homogenizing |
| Matveeva, Sterligov and Lovakov [25] | 2022 | Scientometrics | Yes | Analytical | Homogenizing |
| Chankseliani, Lovakov and Pislyakov [26] | 2021 | Scientometrics | Yes | Analytical | Homogenizing |
| Lovakov and Agadullina [27] | 2019 | Scientometrics | Yes | Analytical | Homogenizing |
| Moskaleva et al. [28] | 2018 | Scientometrics | Yes | Contextual | Homogenizing |

### *3.2. Distribution of authorship*

Of the 14 studies analysed, 9 include at least one author affiliated with a Russian institution. This indicates that a substantial share of publications using the “post-Soviet” category involves research teams with Russian institutional affiliations. This may partly explain the persistence of the category as a familiar analytical frame within certain research traditions.

At the same time, 5 studies were authored exclusively by researchers affiliated with institutions outside Russia. These papers cover similar thematic areas, including collaboration patterns, research evaluation, and field-specific bibliometric analyses, suggesting that the use of the “post-Soviet” category is not confined to a single national research community.

### *3.3. Types of use of the “post-Soviet” category*

The analysed studies differ in how the “post-Soviet” category is used within their analytical frameworks. Two main types of use can be identified: analytical and contextual.

In the majority of cases, the category is used analytically. It serves to define a group of countries as a unit of comparison or as the basis for constructing datasets. In such studies, the selection of countries, the structure of the analysis, and the interpretation of results are organised around the “post-Soviet” grouping (e.g., [20,23]).

In a smaller number of studies, the term appears in a contextual role. In these cases, it is used as a background or descriptive reference, for example to indicate geographic scope or historical context, without directly shaping the analytical design of the study (e.g., [18]).

Overall, the findings show that the “post-Soviet” category is most often embedded in the analytical structure of scientometric research rather than used as a purely descriptive label.

### ***3.4. Interpretation of the category: homogenizing vs. heterogeneous***

The analysis reveals a clear predominance of homogenizing interpretations of the “post-Soviet” category. Of the 14 studies analysed, 13 use the category as a shared explanatory or grouping framework, while only one study treats heterogeneity as analytically central.

In most studies, the “post-Soviet” label is applied as a unifying frame that links countries through a common historical or institutional background (e.g., [26–27]). This includes references to shared legacies such as centrally organised research systems, or patterns of scientific collaboration. Although several studies acknowledge differences between countries, these differences are typically presented as variations within a broader common trajectory rather than as grounds to question the validity of the grouping itself.

Only one study departs from this pattern by explicitly emphasizing the divergence of national research systems and treating heterogeneity as a key analytical dimension [15]. In this case, the category is used with caution and its limitations are explicitly recognised.

Taken together, these findings suggest that the “post-Soviet” category is rarely subjected to critical reflection and is most often employed as a stable and self-evident analytical construct, even in studies that document substantial variation across countries.

### ***3.5. Thematic contexts of use***

The use of the “post-Soviet” category spans several thematic areas within scientometric and research evaluation studies. Most commonly, it appears in analyses of international scientific collaboration, where it is used to examine patterns of co-authorship and the changing structure of regional and global research networks (e.g., [20]).

Another frequent context is research evaluation and metrics. In these studies, the category is applied to compare publication output, citation impact, or the adoption of performance indicators across countries, often in connection with broader discussions of research policy and evaluation systems (e.g., [22]).

The category is also used in studies of publication practices, including the development of specific research fields and their visibility in the global scientific system (e.g., [21]). In addition, several papers focus on the organisation of research systems, such as the relationship between universities and research institutes or the legacy of institutional arrangements inherited from the Soviet period (e.g., [19]).

Despite this thematic diversity, the role of the “post-Soviet” category remains largely consistent across these contexts. It is typically used to define the scope of analysis or to structure comparisons, rather than to introduce a concept that is explicitly examined or critically assessed within the study itself.

## 4. Discussion

The results of this study show that the “post-Soviet” category continues to function as a taken-for-granted analytical frame in contemporary scientometric research. In most cases, it is not introduced or justified as a conceptual choice, but rather appears as a default grouping used to define the scope of analysis or structure comparisons. This pattern is consistent across different types of studies and thematic areas, suggesting that the category is embedded in routine research practice rather than critically examined. At the same time, the predominance of homogenizing interpretations indicates that the category is not only used descriptively, but also carries implicit assumptions about shared characteristics of the grouped countries, even when substantial differences between them are acknowledged.

Over the past three decades, the former Soviet republics have followed markedly different trajectories of political, economic, and scientific development, resulting in substantial differences in their research systems. Comparative research has also shown that shared historical experience does not necessarily translate into comparable contemporary outcomes. Acemoglu, Johnson and Robinson [29] demonstrate that long-term development is shaped by institutional trajectories rather than by broad historical classifications alone. A similar point has been made in the context of research systems. Petr et al. [30], analysing publication practices in Central and Eastern Europe, show that countries often grouped under common regional labels differ substantially in their publication patterns, language use, and integration into international databases. These arguments further question the routine use of the "post-Soviet" category as a basis for grouping countries in contemporary scientometric research.

The assumption that countries sharing a Soviet institutional legacy can be meaningfully treated as a single research-system category is also difficult to reconcile with their subsequent trajectories. The Baltic States provide a particularly illustrative example. Estonia, Latvia, and Lithuania entered the 1990s with very similar levels of internationally indexed research output, yet within two decades their publication volume and citation impact had developed along markedly different paths, which Allik [31] linked partly to differences in national research policies. A broader bibliometric analysis similarly found the development of research systems after the collapse of communist regimes to be complex and country-specific rather than uniform [32]. More recent scholarship has explicitly questioned interpretations of post-Soviet transformation as a unidirectional transition and has emphasized the divergent ways in which Soviet institutional legacies have been dismantled, retained, or reconfigured [33]. Recent scientometric evidence also indicates that differences remain visible even among the three Baltic countries: their scholarly journals exhibit distinct patterns of internationalization, collaboration, visibility, and impact despite their shared historical experience and simultaneous integration into European research structures [34]. Taken together, these studies suggest that a shared Soviet past is insufficient to assume a common contemporary research system and that national institutional and policy trajectories need to be considered in comparative scientometric analysis.

Ukraine provides a particularly clear example of why inherited regional categories require reconsideration. Recent studies of Ukrainian science during the Russo-Ukrainian war show substantial changes in the geography and forms of international scientific collaboration, including the maintenance of research networks without physical mobility and strong collaboration with European and other international partners [35–37]. Such developments make the continued grouping of Ukraine primarily through its former political relationship with Russia increasingly difficult to justify as a representation of its contemporary research system.

The limitations identified in the use of the “post-Soviet” category are not unique, but reflect a broader issue in the use of large-scale regional labels in comparative research. Similar concerns have been raised regarding other commonly used geopolitical categories, particularly those based on shared historical or political experiences. For example, several scholars have argued that the term “post-communist” is inherently temporally bounded and loses its analytical value once the initial period of systemic transformation has passed. Bozóki [38] suggests that countries such as Poland or Hungary should no longer be described as “post-communist” after a certain stage of development, much like Western European countries are not labelled “post-fascist” decades after World War II. Similarly, King [39] argues that the continued use of this label becomes increasingly problematic given the growing divergence among these countries.

A related issue can be observed in the use of categories that are not historical but political or economic in nature. The grouping of BRICS countries, for instance, is grounded in the idea of emerging large economies, yet it does not imply structural coherence in the scientific domain. As shown by Bornmann et al. [40], these countries differ substantially in their scientific performance and development, exhibiting significant disparities in economic, institutional, and research capacities. In this sense, BRICS functions as a heterogeneous political-economic category rather than a unified analytical unit for scientometric comparison.

A similar critique applies to the widely used label “Global South.” While it is often employed as a convenient shorthand, it brings together highly diverse countries with different historical trajectories, institutional contexts, and levels of scientific development. Its conceptual vagueness and internal inconsistency have been widely noted in the literature, as well as its tendency to obscure rather than clarify analytical distinctions [41–42].

Against this background, the use of the “post-Soviet” category appears particularly weak. Unlike BRICS, it lacks a clear economic or policy-based rationale, and unlike “post-communist,” it is rarely treated as a temporally bounded concept. At the same time, it is less frequently subjected to critical reflection than broader labels such as “Global South.” As a result, it tends to function as a residual historical classification that persists in research practice despite the growing divergence of the countries it groups together.

The findings of this study do not suggest that the “post-Soviet” category should be abandoned in all contexts. Rather, its analytical validity depends on the research question and the temporal and conceptual scope of the analysis. The category may remain useful in studies that explicitly focus on historical trajectories, institutional legacies, or the transformation of research systems following the dissolution of the Soviet Union. However, its use becomes problematic when applied to contemporary scientometric comparisons that assume structural similarity between countries. As shown in the analysed studies, the category is often used to group together structurally dissimilar research systems.

In these contexts, the use of the “post-Soviet” label risks obscuring relevant differences and producing misleading comparisons.

Alternative approaches to grouping countries in comparative scientometric research may offer more analytically meaningful frameworks than broad historical categories such as "post-Soviet." Depending on the research question, countries may be grouped according to similarities in funding systems, publication practices, internationalisation, collaboration patterns, or research infrastructures. Country groupings should therefore be selected based on analytical relevance rather than historical habit.

The findings of this study have implications for the responsible use of categories in scientometric research. While much of the existing discussion on responsible metrics has focused on the limitations of indicators, less attention has been given to the role of analytical groupings that structure comparative analyses. Key international initiatives, such as the Leiden Manifesto [43], the Declaration on Research Assessment (DORA) [44], and the Coalition for Advancing Research Assessment (CoARA) [45], emphasise the importance of context, transparency, and the careful interpretation of quantitative indicators. These principles are directly relevant not only to the use of metrics, but also to the categories through which data are aggregated and compared.

This study has a deliberately limited scope. Its findings describe patterns within the selected corpus of scientometric and research evaluation literature and should not be generalised to the use of the "post-Soviet" category across other disciplines. A broader interdisciplinary analysis may reveal different patterns, particularly in fields where the category serves primarily historical, cultural, or geographical purposes.

## 5. Conclusion and recommendations

This study indicates that the “post-Soviet” category continues to be used in scientometric research as a default analytical grouping, despite the growing divergence of the countries it refers to. In most cases, it is applied without explicit justification and is associated with a homogenizing interpretation that does not reflect contemporary differences between research systems. The findings indicate that the routine use of this category as a basis for contemporary scientometric comparison requires stronger analytical justification. Its use risks conflating structurally dissimilar countries and obscuring differences that are essential for meaningful interpretation of research performance and development. At the same time, the category may still be analytically relevant in studies focused on historical trajectories or institutional legacies, provided that its scope and limitations are clearly defined.

Based on these findings, three recommendations can be made. First, the use of the “post-Soviet” category should be explicitly justified, with clear specification of what it captures and what it does not. Second, its automatic application in comparative analyses should be avoided, particularly in studies of contemporary research systems and policies. Third, greater attention should be paid to heterogeneity and ongoing transformations across the countries included in such groupings.

More broadly, the results highlight the need to treat analytical categories as methodological choices rather than neutral descriptors, and to ensure that they are aligned with the empirical realities they are intended to represent. At the same time, the continued use of inherited geopolitical labels should not be seen as analytically innocent. In some cases, such categories risk reproducing simplified and politically loaded narratives that obscure the agency, diversity, and independent trajectories of the countries they describe.

**Conflicts of interest**
The author declares no conflicts of interest.

**Funding**
This study was not supported by any sponsor or funder.

**Data availability statement**
The bibliometric dataset supporting this study is openly available at Zenodo under the Creative Commons Attribution 4.0 International (CC-BY 4.0) licence. The dataset can be accessed at: https://doi.org/10.5281/zenodo.19284989

**Acknowledgements**
The author would like to thank the Ukrainian defenders for making it possible to complete and publish this work under conditions of war.

**AI Contribution Disclosure**
The author declares the use of generative artificial intelligence (GenAI) in the writing process. According to the GAIDeT taxonomy, the following tasks were delegated to GenAI tools under full human supervision: Proofreading and editing, and Adapting and adjusting emotional tone. The GenAI tool used was ChatGPT-6.1 Sol (OpenAI). Responsibility for the final manuscript lies entirely with the author. After using this tool, the author thoroughly reviewed, revised, and edited the content and takes full responsibility for the final version of the manuscript.